\documentclass[conference]{IEEEtran}
\IEEEoverridecommandlockouts

\usepackage{cite}
\usepackage{amsmath,amssymb,amsfonts}
\usepackage{algorithmic}
\usepackage{graphicx}
\usepackage{textcomp}
\usepackage{xcolor}
\def\BibTeX{{\rm B\kern-.05em{\sc i\kern-.025em b}\kern-.08em
    T\kern-.1667em\lower.7ex\hbox{E}\kern-.125emX}}
    
\begin{document}

\title{Quality-Aware HRRP Target Recognition Network for Multistatic Radar Systems
}


\author{\IEEEauthorblockN{1\textsuperscript{st} Guozheng Sun, 2\textsuperscript{nd} Lei Wang*, 3\textsuperscript{rd} Yanhao Wang, 4\textsuperscript{th} Yimin Liu}
\IEEEauthorblockA{\textit{Department of Electronic Engineering}, \textit{Tsinghua University}\\
Beijing, China}}

\maketitle

\begin{abstract}
Radar automatic target recognition (RATR) based on high-resolution range profile (HRRP) has attracted increasing attention for its ability to capture fine-grained structural features.
However, in multistatic radar systems, heterogeneous operating conditions such as varying radar positions and nonideal factors like clutter and interference can lead to multi-view HRRPs with inconsistent imaging quality. Existing recognition methods are generally unable to perceive such quality variations, thereby resulting in degraded recognition performance.
 To address this, we propose a quality-aware multi-view recognition network (QAMN) that explicitly models the reliability of each HRRP for robust multi-view target recognition. 
 QAMN is trained in two stages: a UNet-based encoder is first pre-trained to learn robust HRRP feature representations.
 Subsequently, the encoder is fine-tuned to extract per-view features, while a quality-informed weighting network predicts reliability weights and applies them to weight the feature contributions.
  The weighted features are then concatenated and fed into a feature fusion module that performs efficient cross-view feature integration and classification. 
   Experimental results demonstrate that the proposed QAMN significantly improves recognition performance in multistatic radar systems compared with existing methods.
\end{abstract}


\section{Introduction}

Radar automatic target recognition (RATR) is a technique to identify the category of a target after it has been detected by radar systems~\cite{845214}.
It primarily utilizes the target's time-domain or frequency-domain features, such as high-resolution range profile (HRRP)~\cite{11706723}, micro-motion signatures~\cite{11156139}, inverse synthetic aperture radar (ISAR) images~\cite{wang2019Phase}, and so on.
Among these, HRRP represents the projection of a target's scattering centers along the radar line of sight.
Due to its advantages in rapid imaging and capturing rich target structure details, HRRP has been widely used in RATR~\cite{11270249}. 

\begin{figure}[htbp]
  \centering
  \includegraphics[width=\linewidth]{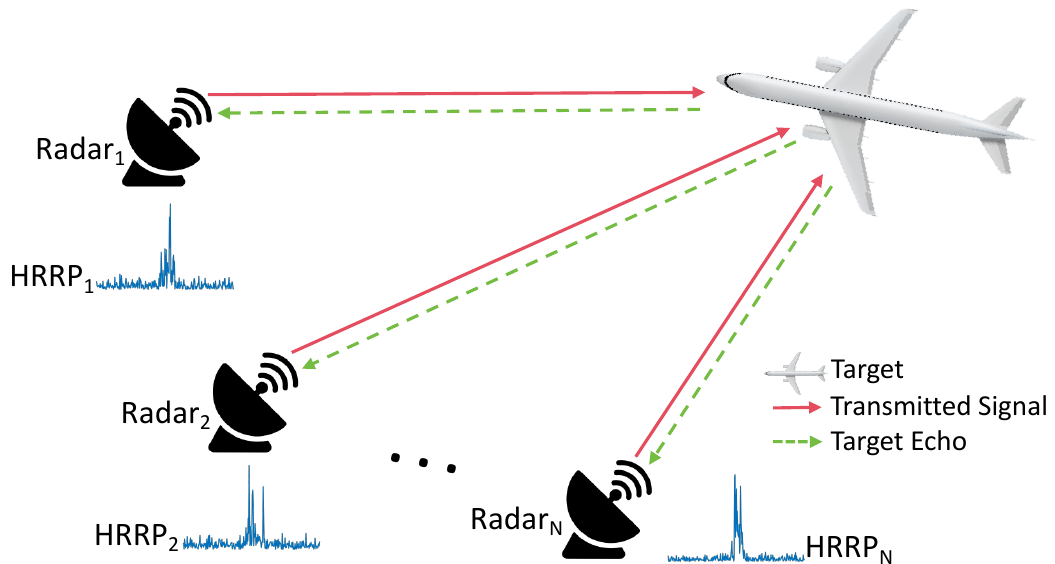}
  \caption{Schematic of the multistatic radar system.}
  \label{fig:intro}
  \end{figure}

 Traditional HRRP recognition methods generally follow a three-stage pipeline consisting of data preprocessing, feature extraction, and classifier design~\cite{li1993using}.
  Since the recognition performance heavily relies on the quality of the extracted features, prior research has focused on developing handcrafted feature descriptors~\cite{5605267,8756029}.
   However, these approaches depend strongly on expert domain knowledge and often incur high computational costs, which limits their practicality in real-world applications.
  In recent years, deep learning-based recognition methods have gained significant attention due to their ability to automatically learn hierarchical features from HRRP data~\cite{feng2017radar}. 
  Convolutional neural networks (CNNs) have been particularly successful in this domain, achieving state-of-the-art performance in HRRP recognition tasks~\cite{liu2025radar}. 
  Recurrent neural networks (RNNs) and transformer-based models have also been explored for their ability to capture temporal dependencies and long-range interactions in HRRP data~\cite{chen2024adaptive}. 
  
 \begin{figure*}[htbp]
  \centering
  \includegraphics[width=\linewidth]{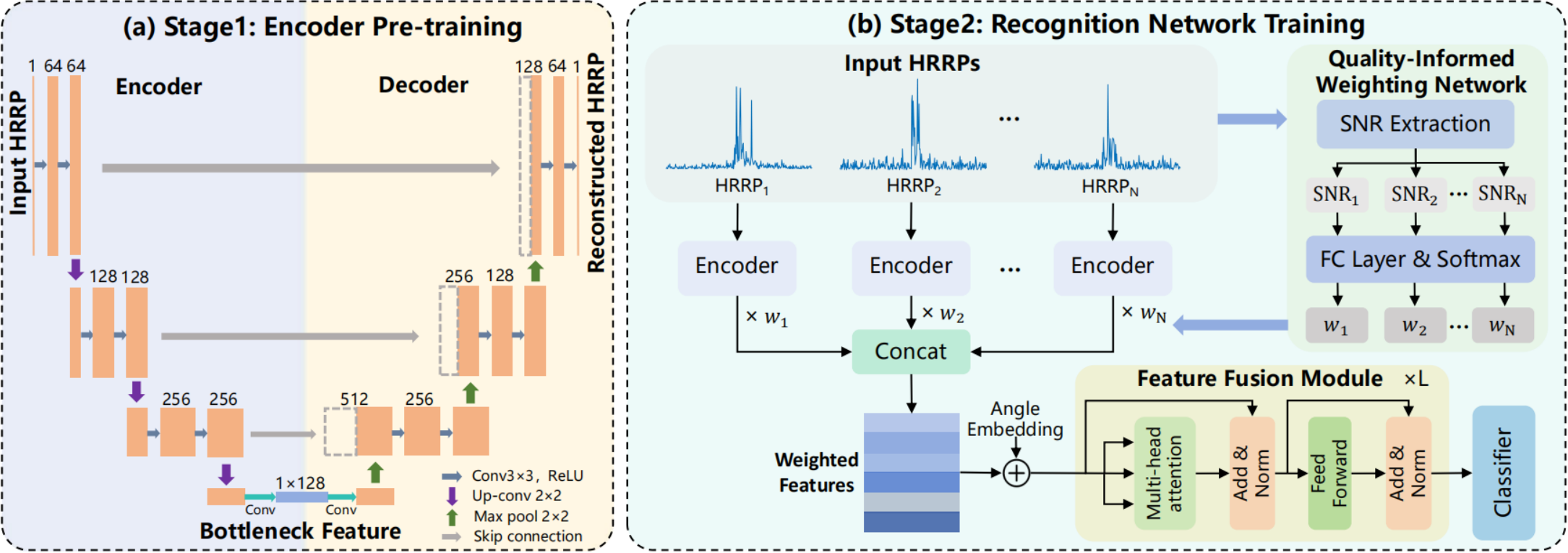}
  \caption{Overall framework of the quality-aware multi-view HRRP recognition (QAMN) in multistatic radar systems.}
  \label{fig:main}
  \end{figure*}

Recently, multistatic radar systems have significantly improved target detection and tracking performance. Meanwhile, in the domain of RATR, multiple spatially separated radar sensors collect HRRPs from different perspectives in multistatic radar systems, as shown in Fig.~\ref{fig:intro}. It can provide complementary information that enhances recognition performance~\cite{sun2024adaptive,fan2021multi,li2025complex}.
 Accordingly, multi-view HRRP recognition methods have been developed to leverage the complementary information from different radar perspectives~\cite{lu2023dsnn,zhang2025hrrpseqnet}. 
However, the HRRPs obtained from different radar sensors often exhibit varying imaging quality due to heterogeneous operating conditions, such as different radar-target distances and transmitted signal power, as well as nonideal factors like clutter and interference~\cite{su2025multiple, 11536784}.
This variation in quality is typically reflected in different signal-to-noise ratios (SNRs) of the HRRPs.
For example, the received signal power decreases with the fourth power of the target distance according to the radar equation~\cite{barton2013radar}, resulting in significant SNR variations in HRRP across different views. 
While some existing studies have proposed multi-view HRRP recognition methods under low-SNR conditions~\cite{liu2025noise}, they typically assume that all input HRRPs share the same SNR level and are therefore unable to adaptively adjust the contribution of each HRRP according to its actual quality. 
 As a result, their recognition performance degrades when confronted with HRRPs of inconsistent quality.

 To address the challenges posed by varying HRRP quality in multistatic radar systems, we propose a quality-aware multi-view HRRP recognition network (QAMN).
  QAMN explicitly models the reliability of each HRRP view using its SNR, enabling the network to adaptively weight per-view contributions according to their quality. 
  Specifically, QAMN comprises three key components: a UNet-based encoder for extracting noise-invariant representations, a quality-informed weighting module that predicts reliability weights, and a transformer-based feature fusion module that performs cross-view feature interaction and classification.
QAMN is trained in two stages. In the first stage, the UNet-based encoder is pre-trained to learn robust and noise-invariant feature representations from single-view HRRP. 
In the second stage, the encoder is fine-tuned to extract per-view feature, while the quality-informed weighting network predicts reliability weights that modulate the contribution of each view. 
The weighted features are then concatenated and fed into the transformer-based fusion module, which performs efficient cross-view feature integration and target classification.
 Experimental results demonstrate that QAMN significantly improves recognition performance in multistatic radar systems compared with existing methods.
\section{Formulation of Multi-view HRRP}
Consider that all radars transmit identical linear frequency-modulated (LFM) waveforms in multistatic radar system:
\begin{equation}
s_i(t) = a(t) \cdot e^{j2\pi f_0 t}
= \text{rect}\left(\frac{t}{T}\right) e^{j\pi \frac{B}{T} t^2} e^{j2\pi f_0 t},
\label{eq:lfm_modulated}
\end{equation}
where $i = 1, 2, \ldots, I$ and $I$ is the number of radars. \(a(t)\) denotes the baseband signal, \(\text{rect}(t/T)\) is a rectangular window with pulse width \(T\), \(B\) is the signal bandwidth, and \(f_0\) is the carrier frequency. 

Assuming that the i-th received echo is contaminated by additive noise \(n_i(t)\), the frequency-domain representation of the demodulated echo becomes:
\begin{equation}
S_i(f) = \sum_k \frac{\sigma_i^k}{2\pi (R_i^k)^2} A(f) e^{-j2\pi(f + f_0)\frac{2 R_i^k}{c}} + N_i(f),
\label{eq:st_clean_noise}
\end{equation}
where \(A(f)\) denotes the Fourier transform of $a(t)$, \(c\) is the speed of light, \(\sigma_i^k\) represents the complex scattering coefficient of the \(k\)-th scatterer from the i-th view, \(R_i^k\) denotes the distance from the \(k\)-th scatterer to the i-th radar, and \(N_i(f)\) is the Fourier transform of \(n_i(t)\).
Matched filtering is subsequently performed on Equation~(\ref{eq:st_clean_noise}) by multiplying it with the complex conjugate of \(A(f)\), yielding:
\begin{small}
\begin{equation}
\begin{split}
Y_i(f) &= S_i(f) A^*(f) \\
     &= \sum_{k} A_i^k \, \text{rect}\left( \frac{f}{B} \right)
        e^{-j 2\pi (f + f_0)  \frac{2R_i^k}{c}}
        + N_i(f)A^*(f),
\end{split}
\label{eq:compressed_noise}
\end{equation}
\end{small}
where $A_i^k=\frac{\sigma_i^k}{2\pi (R_i^k)^4}$ denotes the amplitude of the corresponding scatterer.
After applying the inverse Fourier transform, the time-domain expression of the i-th HRRP can be obtained:
\begin{small}
 \begin{equation}
y_i(t) =
\sum_{k} {A}_i^k B\, \text{Sinc} \left( B \left( t - \frac{ 2R_i^k}{c} \right) \right)
e^{-j\frac{4\pi f_0 R_i^k}{c}}
+ n_i'(t),
\label{eq:HRRP_noise}
\end{equation}   
\end{small}
where $\mathrm{Sinc}(x) = \frac{\sin(\pi x)}{\pi x}$ and \(n_i'(t)\) is the time-domain noise resulting from the inverse Fourier transform of \(N_i(f)A^*(f)\).

\section{Methodology}

\begin{figure}[tbp]
  \centering
  \includegraphics[width=\linewidth]{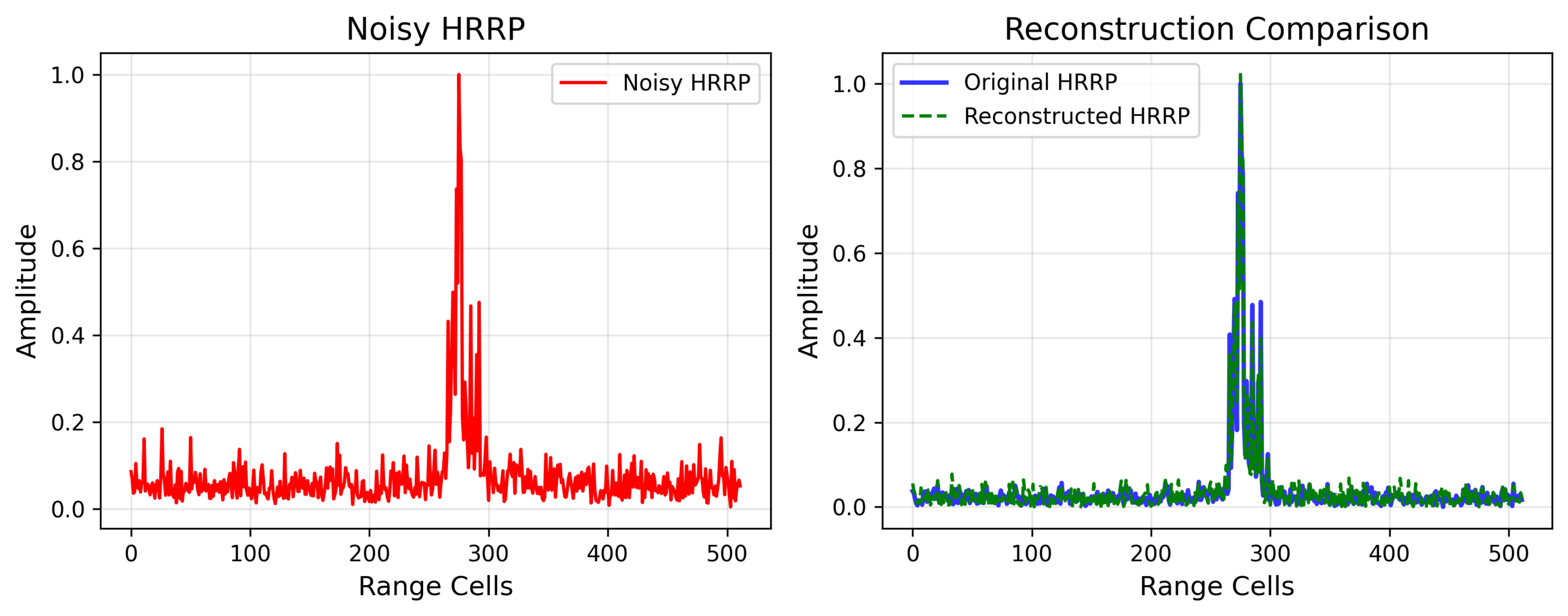}
  \caption{Comparison of UNet-based encoder performance on noise-invariant feature extraction.}
  \label{fig:unet_comparison}
  \end{figure}


 \subsection{UNet-based Encoder Pre-training}
To extract robust and noise-invariant features from HRRPs, we adopt a UNet-based encoder architecture trained through a self-supervised denoising task. 
As shown in Fig.~\ref{fig:main}(a), the UNet follows an encoder-decoder design with skip connections, which help preserve fine-grained structural information during feature extraction.

In the pre-training stage, the network is optimized as a denoising autoencoder.
We first generate a noisy version of the HRRP by adding white Gaussian noise to the original HRRP.
Then the noisy HRRP is fed into the network, while the original HRRP serves as the reconstruction target. 
During the training phase, the encoder progressively downsamples the input to learn hierarchical representations at multiple scales, ultimately compressing the signal into a compact bottleneck feature. 
The decoder then mirrors this process to reconstruct the original HRRP.
The reconstruction objective is formulated using the mean squared error (MSE) loss:
\begin{equation}
    \mathcal{L}_{\text{MSE}} = \frac{1}{N} \sum_{n=1}^{N} || \mathrm{HRRP}_{\text{recon}}(n) - \mathrm{HRRP}_{\text{ori}}(n) ||^2,
\end{equation}
where $\mathrm{HRRP}_{\text{recon}}(n)$ is the reconstructed HRRP value at index $n$, $\mathrm{HRRP}_{\text{ori}}(n)$ is the corresponding original HRRP value,
 and $N$ is the length of the HRRP.
    
This training strategy encourages the encoder to suppress noise-induced fluctuations and concentrate on extracting the stable structural characteristics of the HRRP, laying a solid foundation for the subsequent feature fusion and target recognition. 
A comparison between the noisy input and the reconstructed HRRP is illustrated in Fig.~\ref{fig:unet_comparison}. 
It can be observed that the UNet-based encoder effectively suppresses noise and recovers the underlying target structure, demonstrating its capability to learn noise-invariant features.

\subsection{Quality-Aware Recognition Network Training}
  After pre-training, the UNet-based encoder is fine-tuned for multi-view HRRP recognition. 
  Let $\mathrm{HRRP}_i$ denote the HRRP from radar $i$, the encoder extracts its bottleneck feature $f_i \in \mathbb{R}^{d}$ as:
  \begin{equation}
      f_i = \mathrm{Encoder}(\mathrm{HRRP}_i).
  \end{equation}

\paragraph{\textbf{Quality-Informed Weighting Network}}

Since HRRPs collected from different radars may have varying imaging quality, 
we employ a quality-informed weighting network to assign view-specific reliability weights, as shown in Fig.~\ref{fig:main}(b).
First, we propose an SNR estimation method based on a thresholding strategy. Specifically, we define an amplitude threshold $\tau$ to partition the HRRP signal $\mathrm{HRRP}_i(n)$ into signal and noise regions:
\begin{equation}
\begin{split}
\mathcal{S}_i &= \{\mathrm{HRRP}_i(n) \mid \mathrm{HRRP}_i(n) \geq \tau\}, \\
\mathcal{N}_i &= \{\mathrm{HRRP}_i(n) \mid \mathrm{HRRP}_i(n) < \tau\}.
\end{split}
\end{equation}
 The signal and noise power are computed as:
\begin{equation}
P_{s,i} = \frac{1}{|\mathcal{S}_i|} \sum_{x \in \mathcal{S}_i} x^2, \quad P_{n,i} = \frac{1}{|\mathcal{N}_i|} \sum_{x \in \mathcal{N}_i} x^2,
\end{equation}
where $|\mathcal{S}_i|$ and $|\mathcal{N}_i|$ denote the cardinality of each region, and $x$ represents the amplitude of a HRRP range cell belonging to either the signal region $\mathcal{S}_i$ or the noise region $\mathcal{N}_i$. The SNR for $\mathrm{HRRP}_i$ is then calculated as:
\begin{equation}
\mathrm{SNR}_i = 10 \log_{10} \left( \frac{P_{s,i}}{P_{n,i}} \right) .
\end{equation}

\begin{figure}[tbp]
  \centering
  \includegraphics[width=\linewidth]{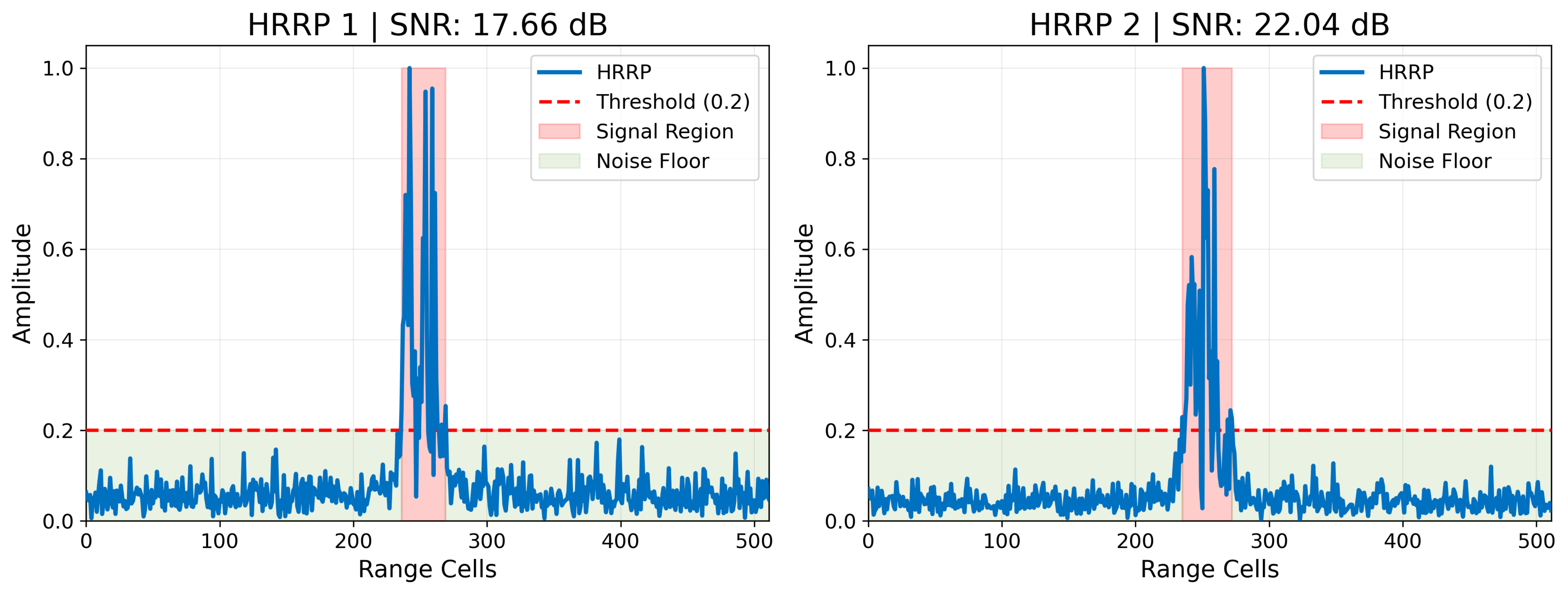}
  \caption{Visualization of the SNR estimated results.}
  \label{fig:snr_extraction}
  \end{figure}

The examples of the estimated SNRs are shown in Fig.~\ref{fig:snr_extraction}, where the threshold is set to 0.2. 
The quality-informed weighting network then predicts a reliability weight for each view. Specifically, the weight $w_i$ associated with view $i$ is computed using a two-layer fully connected layer (FC) followed by softmax normalization:
\begin{equation}
w_i = \frac{\exp(\mathrm{FC}(\mathrm{SNR}_i))}{\sum_{m=1}^{I} \exp(\mathrm{FC}(\mathrm{SNR}_m))}.
\end{equation}

Then the weighted feature vector for view $i$ is obtained by scaling the extracted feature with its reliability weight:
\begin{equation}
\tilde{f}_i = w_i \cdot f_i.
\end{equation}

The weighted feature vectors from all views are then concatenated to form the combined feature representation:
\begin{equation}
F = \text{Concat}(\tilde{f}_1, \tilde{f}_2, \ldots, \tilde{f}_I) \in \mathbb{R}^{I \times d}.
\label{eq:weighted_feature}
\end{equation}

\paragraph{\textbf{Transformer-based Feature Fusion Module}}
To effectively integrate complementary information of the HRRP across different views, we employ a transformer-based~\cite{vaswani2017attention} feature fusion module, as shown in Fig.~\ref{fig:main}(b).

To exploit the azimuth-sensitive property of HRRPs, we propose an angle embedding ($AE$) method to incorporate the spatial geometric information of multi-view observations, which maps the relative radar-target pose into a high-dimensional feature space.
The angle embedding for the $i$-th view is defined as:
\begin{equation}
\begin{split}
    AE_{(i,2j)} &= \sin\left( \frac{\theta_i}{10000^{2j/d}} \right), \\
    AE_{(i,2j+1)} &= \cos\left( \frac{\beta_i}{10000^{2j/d}} \right),
\end{split}
\end{equation}
where $j \in \{0, \ldots, d/2 - 1\}$ denotes the dimension index, $\theta_i$ and $\beta_i$ represent the azimuth and elevation angles of the $i$-th view, respectively. 
The angle embedding is then added to the weighted feature $F$ to obtain the angle-embedded feature $\tilde{F}$:
\begin{equation}
    \tilde{F} = F + AE.
\end{equation}

We then employ the multi-head self-attention mechanism to $\tilde{F}$ to capture the cross-view complementary information. For each head $h \in \{1, \ldots, H\}$, $\tilde{F}$ are projected into query $Q_h$, key $K_h$, and value $V_h$ representations:
\begin{equation}
    Q_h = \tilde{F} W_h^Q, \quad K_h = \tilde{F} W_h^K, \quad V_h = \tilde{F} W_h^V,
\end{equation}
where $W_h^Q, W_h^K, W_h^V \in \mathbb{R}^{d \times d_k}$ are learnable matrices that project the input features into $d_k$-dimensional attention subspaces, with $d_k$ being the dimensionality of each head. 
The attention output for a single head is computed as follows:
\begin{equation}
    \text{head}_h = \text{Softmax}\left( \frac{Q_h K_h^\top}{\sqrt{d_k}} \right) V_h.
\end{equation}

The outputs of all $H$ heads are concatenated and projected by a matrix $W^O \in \mathbb{R}^{Hd_k \times d}$ to form the multi-head attention output:
\begin{equation}
    F_{\text{att}} = \text{Concat}(\text{head}_1, \ldots, \text{head}_H) W^O.
\end{equation}

$F_{\text{att}}$ is then combined with the embedded feature $\tilde{F}$ via a residual connection and layer normalization:
\begin{equation}
    F_{\text{res}} = \text{LayerNorm}(\tilde{F} + F_{\text{att}}),
\end{equation}
which is followed by a feed-forward network (FFN) and an additional residual connection with normalization:
\begin{equation}
    F_{\text{out}} = \text{LayerNorm}(F_{\text{res}} + \text{FFN}(F_{\text{res}})).
\end{equation}

The above procedure is repeated with $L$ stacked transformer encoder layers. Finally, the fused feature representation $F_{\text{out}}$ is passed through a softmax classifier to obtain the predicted result.
The recognition network is trained end-to-end using the cross-entropy loss function:
\begin{equation}
    \mathcal{L}_{\text{CE}} = -\sum_{c=1}^{C} y_c \log(\hat{y}_c),
\end{equation}
where $C$ is the number of target classes, $y_c$ is the ground truth label for class $c$, and $\hat{y}_c$ is the predicted probability for class $c$ obtained from the softmax output of the classifier.

\section{Experimental Results}
\subsection{Experimental Settings}

\paragraph{\textbf{Dataset}}
\begin{figure}[tbp]
  \centering
  \includegraphics[width=\linewidth]{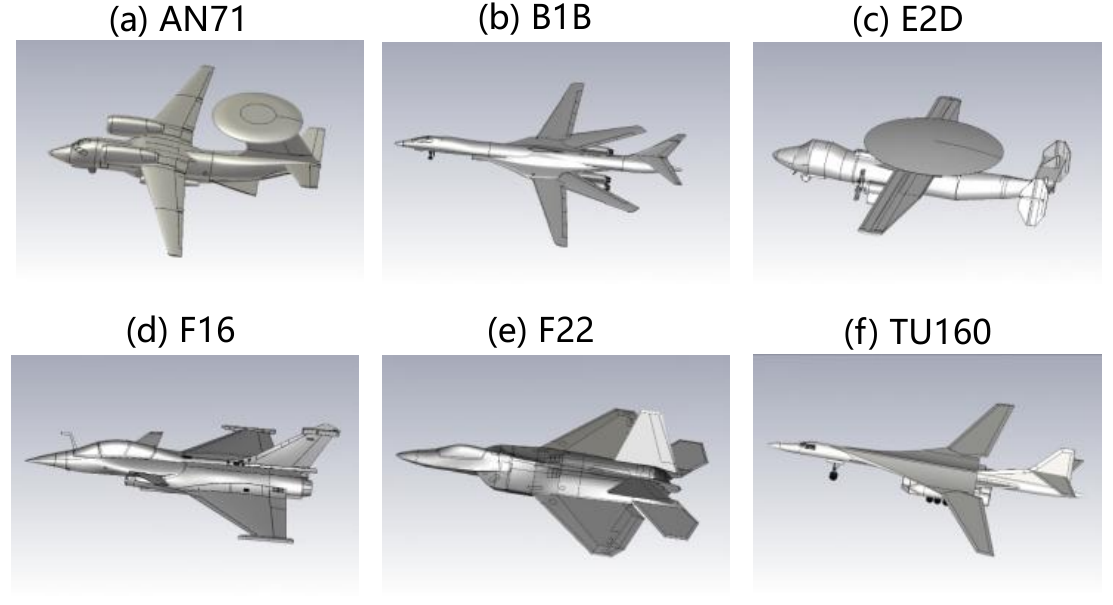}
  \caption{Visualization of the simulated aircrafts in CST.}
  \label{fig:plane}
  \end{figure}

We simulate a multistatic radar system with $I=6$ radars, resulting in 6 distinct HRRP views per observation. 
The dataset is generated using the CST electromagnetic simulation software, where the radar operates at a carrier frequency of 3GHz, with a 320MHz bandwidth and a pulse width of 100$\mu s$.
The dataset comprises 6 classes of aircraft (AN71, B1B, E2D, F16, F22, and TU160, as shown in Fig.~\ref{fig:plane}),  with a training set containing 6,072 samples and a testing set containing 1,524 samples.
 Each sample consists of 6 HRRPs with a dimensionality $N=512$.
To simulate varying HRRP quality, we introduce additive white Gaussian noise to the HRRPs, controlling the SNR levels between 15dB and 25dB randomly.

\paragraph{\textbf{Hyperparameter Details}}

During the pre-training stage, the UNet-based encoder is trained for 50 epochs using the Adam optimizer with a learning rate of 0.001 and a batch size of 64. 
And the dimension of the bottleneck feature is set to $d=128$.
In the second stage, the entire recognition network is trained for 100 epochs with a learning rate of 0.0001 and a batch size of 64.
The transformer-based feature fusion module consists of $L=2$ layers, each with $H=4$ attention heads and a dimension of $d_k=128$. 
All experiments are conducted using PyTorch on a single NVIDIA RTX 4090 GPU.

\subsection{Recognition Performance Comparison}

To evaluate the effectiveness of the proposed QAMN, we compare it against several multi-view HRRP recognition methods, including DNN-MVF~\cite{fan2021multi}, DSNN~\cite{lu2023dsnn}, Manifold-Net~\cite{sun2024adaptive}.
In addition, we further compare our method with two ablated variants to validate the contribution of each proposed component.
QAMN-v1 removes the quality-informed weighting network and treats all views uniformly.
QAMN-v2 replaces the UNet-based encoder with a ResNet-18 backbone to assess the impact of the encoder architecture.
In addition, the Accuracy (Acc.), Precision (Prec.), Recall (Rec.), and F1-score (F1.) are utilized as quantitative metrics to quantify the recognition performance.

\begin{table}[tbp]
\centering
\caption{Recognition performance of different methods.}
\begin{tabular}{lcccc}  
\hline
\textbf{Method} & \textbf{Acc. (\%)} & \textbf{Prec. (\%)} & \textbf{Rec. (\%)} & \textbf{F1. (\%)} \\
\hline
DNN-MVF & 85.50 & 88.74 & 85.50 & 85.67 \\
DSNN & 88.45 & 88.76 & 88.45 & 88.50 \\
Manifold-Net & 90.29 & 90.45 & 90.29 & 90.32 \\
QAMN-v1 & 91.99 & 92.46 & 91.99 & 92.03 \\
QAMN-v2 & 92.19 & 92.28 & 92.19 & 92.17 \\
\textbf{QAMN} & \textbf{95.67} & \textbf{95.70} & \textbf{95.67} & \textbf{95.67} \\
\hline
\end{tabular}
\label{tab:comparison}
\vspace{-1em}
\end{table}

\begin{figure}[tbp]
  \centering
  \includegraphics[width=\linewidth]{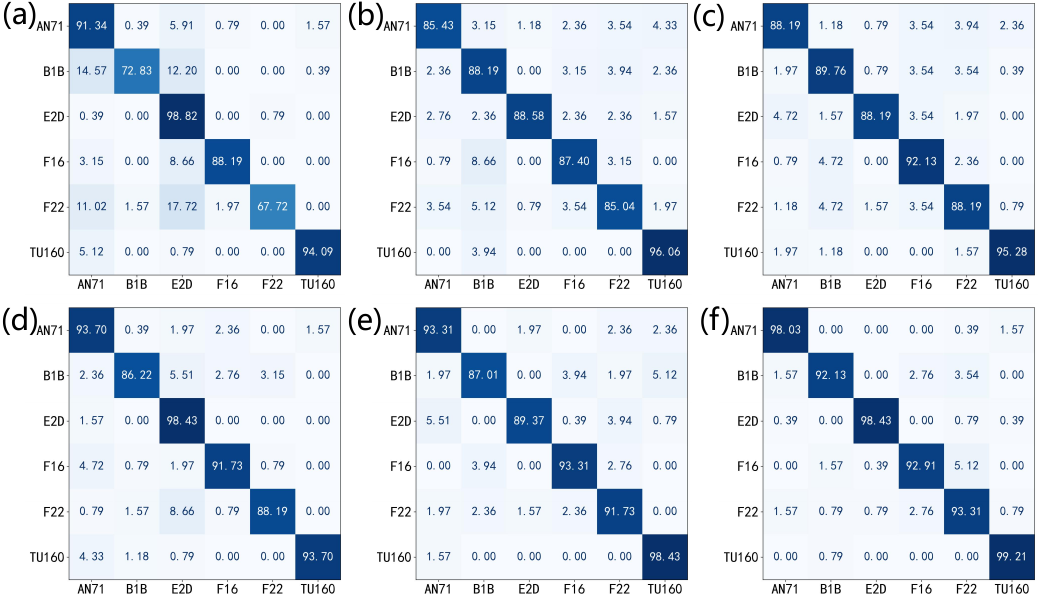}
  \caption{Confusion matrices of different methods. (a) DNN-MVF. (b) DSNN. (c) Manifold-Net. (d) QAMN-v1. (e) QAMN-v2. (f) QAMN.}
  \label{fig:confusion_matrix}
  \end{figure}
\begin{figure}[tbp]
  \centering
  \includegraphics[width=\linewidth]{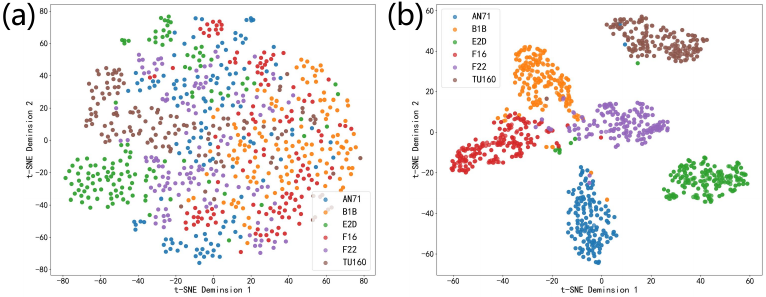}
    \caption{t-SNE visualizations of the learned feature representations. (a) Features of the original HRRP. (b) Features extracted by QAMN.}
    \label{fig:tsne}
    \vspace{-1em}
    \end{figure}

\paragraph{\textbf{Comparison of Recognition Performance}}
As shown in Table~\ref{tab:comparison}, the proposed QAMN significantly outperforms all baseline methods across all evaluation metrics, demonstrating its superior capability in handling varying HRRP quality for multistatic radar systems.
Specifically, QAMN achieves an accuracy of 95.67\%, exceeding the best baseline (Manifold-Net) by a substantial 5.38\% margin.
Similar gains are observed in precision, recall, and F1-score, further confirming the effectiveness of the proposed method.
Additionally, the results of two ablated variants demonstrate that the combination of UNet-based encoder pre-training and quality-informed weighting enables QAMN to fully extract noise-invariant features while maintaining strong robustness under inconsistent HRRP quality conditions, thereby improving recognition performance.
\paragraph{\textbf{Confusion matrices and feature visualization}}
To further demonstrate the performance of QAMN, we present the confusion matrices of different methods in Fig.~\ref{fig:confusion_matrix}.
The confusion matrix reveals that QAMN achieves high classification accuracy across all classes, with only a few misclassifications occurring between similar classes. 
Additionally, we plot the t-SNE visualization results in Fig.~\ref{fig:tsne}, which show that the features extracted by QAMN form well-separated clusters corresponding to each target class. It further demonstrates the model's strong discriminative feature learning capability.

\section{Conclusion}

In this paper, we propose a quality-aware HRRP target recognition network for multistatic radar systems.
 The network explicitly models the contribution of each HRRP view using SNR, allowing for adaptive weighting of HRRP features based on their quality.
The overall architecture is designed to extract noise-robust representations and integrate complementary information from multi-view HRRPs in multistatic radar systems, while a quality-informed weighting mechanism adaptively emphasizes reliable HRRPs and suppresses low-quality inputs. 
Experimental results demonstrate that our method significantly outperforms existing methods, confirming its robustness under varying HRRP quality conditions. 
Future work will explore the extension of this framework to measured datasets and more challenging real-world scenarios. 
\bibliographystyle{ieeetr}
\bibliography{reference}
\end{document}